# Nonvolatile ferroelectric modulation of resistivity in ultrathin metals

Mingxing Wu[1*], Valentine Gillioz[1], Bixin Yan[1], Giovanni Gandini[1], Sofia Re[1], Ipek Efe[1], Alexandre Baigol Sisó[2], Laura Bégon-Lours[2], Paul Noël[3], Morgan Trassin[1†], and Pietro Gambardella[1‡]

*[1]Department of Materials, ETH Zurich, 8093 Zurich, Switzerland*

*[2]Department of Information Technology and Electrical Engineering, ETH Zürich, 8092 Zürich, Switzerland*

*[3]Université de Strasbourg, CNRS, IPCMS, UMR 7504, Strasbourg F-67034, France*

We report nonvolatile electric modulation of charge transport in ultrathin metallic films via the ferroelectric field effect at ferroelectric-metallic interfaces. Taking $Pb(Zr_xTi_{1-x})O_3/Pt$ heterostructures as a model system, we show that the reversal of the PZT polarization with a single voltage pulse induces a change in resistivity larger than 3% in 1-nm-thick Pt at room temperature. The effect scales with the remanent polarization of selected ferroelectric systems and inversely with the carrier concentration, as expected for a field-effect modulation mechanism. Furthermore, the thickness dependence measurements reveal an unexpected enhancement of the resistivity modulation in Pt layers thinner than 3 nm, marking a crossover to a mixed carrier-concentration and mobility modulation regime. The observed resistivity modulation is robust and universal across various ferroelectric-metal systems, highlighting a versatile means for nondestructive readout of polarization states in ferroelectric capacitors.

## I. INTRODUCTION

Ferroelectric materials possess switchable spontaneous polarization. Once integrated in multilayer architectures, the manipulation of the ferroelectric surface charge accumulation enables field-effect control of electronic states in adjacent layers. Unlike conventional electrostatic gating, ferroelectric control is intrinsically nonvolatile owing to the remanent ferroelectric polarization and can be reversibly switched on a sub-nanosecond timescale [1,2]. Moreover, the reversal of ferroelectric polarization can modulate the surface carrier concentration up to $10^{14}$ electrons/cm$^2$, far exceeding the limit of standard electrostatic gating on the order of $10^{13}$ electrons/cm$^2$ [3]. These unique characteristics have been widely exploited for the ferroelectric control of a broad range of physical properties, including carrier density [4–8], spin transport [9–13], magnetism [14–18], and superconductivity [19–21].

Most studies of ferroelectric field effects have focused on low-carrier-concentration systems [5,22,23], particularly semiconductors, where a large electrostatic modulation ratio is readily achievable. A key challenge in semiconductors is the incomplete screening of polarization charges, which gives rise to depolarization fields and compromises the scalability of the ferroelectric constituent [24,25]. Metals largely overcome this limitation through nearly complete charge screening, enabling robust ferroelectric control in capacitor heterostructures. The trade-off, however, comes at the expense of substantially reduced modulation efficiency: the intrinsically high carrier concentration of metals (~ $10^{22}$–$10^{23}$ electrons/cm$^3$) confines the electric field to an ultrathin surface region on the order of the Thomas–Fermi screening length, typically less than 1 Å [26]. For this reason, ferroelectric field effects in metals have received relatively little attention, and metals integrated into ferroelectric heterostructures have long been regarded merely as passive gate electrodes. Nonetheless, as metallic films approach the ultrathin limit, an increasingly larger fraction of carriers becomes susceptible to electrostatic modulation [27–29]. This emerging capability enables ultrathin metallic films to probe the polarization states of adjacent ferroelectric layers. Despite this promising prospect, the ferroelectric field-effect modulation in ultrathin metallic films has remained unexplored, and the governing principles for its modulation efficiency have yet to be established.

[*] Contact author: mingxing.wu@mat.ethz.ch
[†] Contact author: morgan.trassin@mat.ethz.ch
[‡] Contact author: pietro.gambardella@mat.ethz.ch

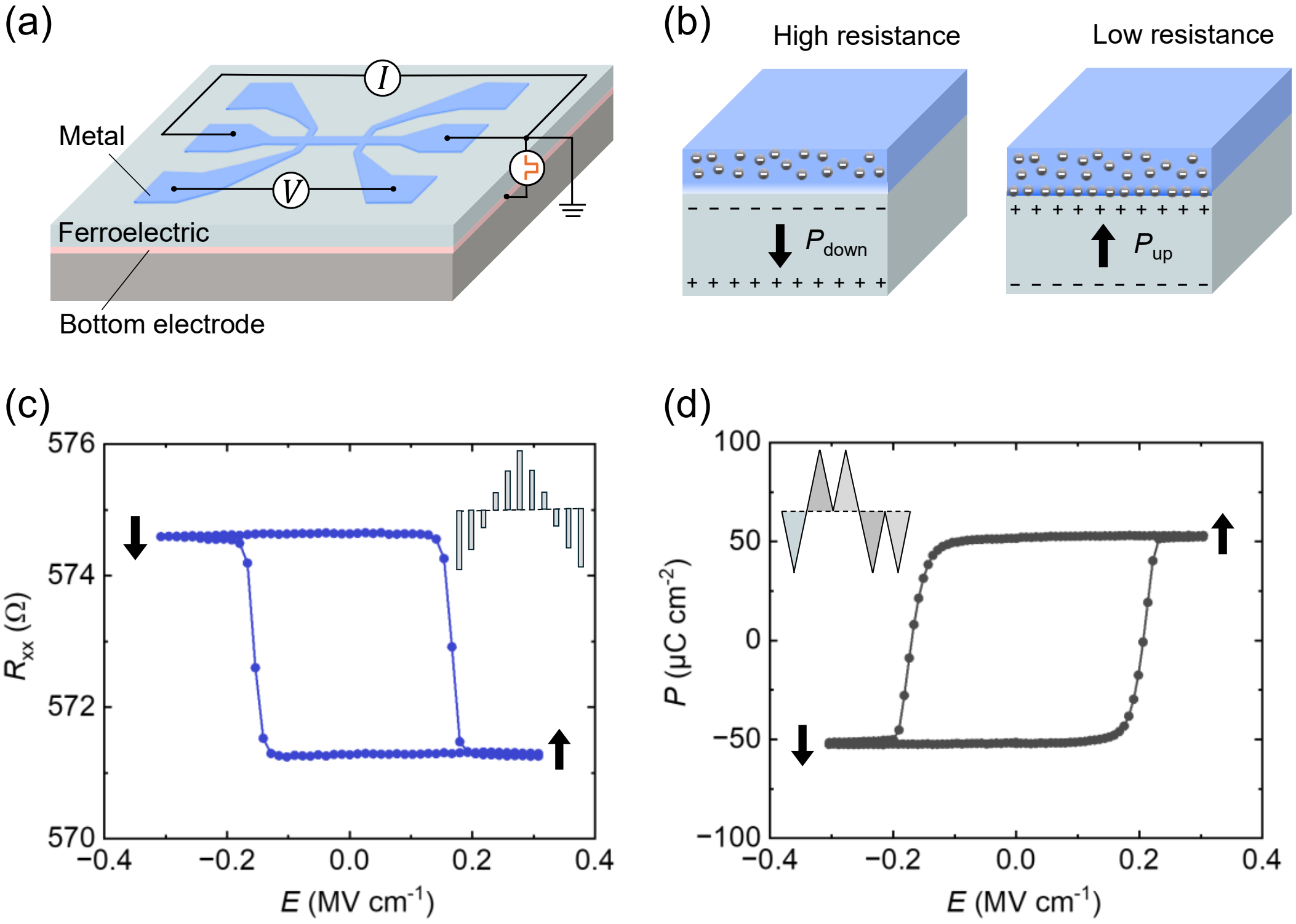

FIG. 1. Nonvolatile resistivity modulation via ferroelectric polarization. (a) Schematic of the ferroelectric-metallic heterostructure and the measurement circuit. (b) Illustration of electron redistribution upon the reversal of ferroelectric polarization. The depletion or accumulation of charges at the interface induced by the ferroelectric polarization results in high- or low-resistance states. (c) Longitudinal resistance $R_{xx}$ measured after individual pulse voltages of varying amplitude in a PZT(100 nm)/Pt(3 nm) device. The pulse duration was set to 100 μs. A probing current of 5 μA was applied to measure $R_{xx}$ after each poling pulse. (d) Polarization hysteresis loop obtained using the PUND measurement, where continuously ramping voltages were applied. The insets in (c) and (d) show the schematics of applied voltages for resistivity modulation and PUND measurements, respectively.

In this work, we investigate the ferroelectric field-effect control of charge transport in metallic thin films of Pt coupled to $Pb(Zr_xTi_{1-x})O_3$ (PZT), $La_{0.15}Bi_{0.85}FeO_3$ (LaBFO), and $Hf_{0.5}Zr_{0.5}O_2$ (HZO). A pronounced modulation of resistivity of up to 3.3% is observed in ultrathin Pt upon switching of the large remanent polarization of PZT. By performing additional measurements on Cu and Au films, we demonstrate a scaling relationship between resistivity modulation and ferroelectric polarization across a variety of ferroelectric and metallic layers. Additionally, as the Pt thickness decreases below 3 nm, we find an unexpected enhancement of the resistivity modulation. To account for this behavior, we propose a semiclassical model incorporating both carrier concentration modulation by the displacement field and an additional contribution from carrier mobility modulation. We find that the carrier concentration dominates the resistivity modulation in the thick-film regime, whereas both carrier concentration and mobility contribute in the ultrathin regime. Notably, the thickness dependence of resistivity modulation differs from that of the resistivity itself, giving rise to a nonlinear relationship between the two quantities. Finally, we establish the ultrathin metallic layer as an active electrical probe for nondestructive polarization-state readout, investigation of domain-switching dynamics, and ferroelectric fatigue diagnostics in simple ferroelectric capacitors.

## II. RESULTS AND DISCUSSION

Figure 1(a) schematically illustrates the ferroelectric-metal heterostructure under investigation and the measurement circuit. We start with a heterostructure comprising a (001)-oriented ferroelectric PZT layer epitaxially grown on a $SrRuO_3$-buffered $SrTiO_3$ single-crystalline substrate using pulsed laser deposition. A top Pt electrode was subsequently deposited ex situ by dc magnetron sputtering. The films were finally patterned into Hall-bar geometries using standard photolithography. For electrical measurements, the ferroelectric polarization was reversibly switched by square-wave voltage pulses applied between the bottom electrode and the metallic layer, after which the longitudinal resistance ($R_{\mathrm{xx}}$) was detected using a dc probe.

The reversal of the ferroelectric polarization induces an interfacial charge modulation $\delta Q = \Delta(\varepsilon_0 E + P)$, where $E$ is the external electric field, $P$ is the ferroelectric polarization, and $\varepsilon_0$ is the permittivity of free space. In the absence of an external electric field, the interfacial charge modulation is dominated by the polarization term, yielding $\delta Q = 2P_{\mathrm{r}}$, where $P_{\mathrm{r}}$ denotes the remnant ferroelectric polarization. The capacitor heterostructure consists of two distinct interfaces, where the top ferroelectric/metal interface is the focus of this work, as illustrated in Fig. 1(b). When the polarization points downward, electrons are depleted near the interface (left panel), leading to an increased resistance in the metallic layer. In contrast, upward polarization attracts electrons toward the interface (right panel), resulting in a decrease in resistance. Figure 1(c) presents the modulation of $R_{\mathrm{xx}}$ induced by electric field-induced switching of the ferroelectric polarization in a PZT (100 nm)/Pt (3 nm) heterostructure, and the inset illustrates the applied voltage pulse sequence. The resistance change follows the ferroelectric hysteretic behavior and closely matches the ferroelectric polarization hysteresis loop obtained from a positive-up-negative-down (PUND) measurement on the same system, as shown in Fig. 1(d). Here, the PUND measurement is performed on a single 50-µm-diameter capacitor under consecutive triangular voltage ramps (inset of Fig. 1d). We note here that the switching fields of both resistivity modulation and PUND hysteresis loops are about 0.2 MV/cm, consistent with previous work [30]. This demonstrates that the observed modulation is directly coupled to the reversal of ferroelectric polarization, allowing the metallic layer to function as an electrical probe of the polarization state in ferroelectric capacitors. In contrast to conventional readout strategies, such as PUND measurements, which require destructive polarization switching, or tunneling-current-based readout [31], which is limited to ultrathin ferroelectric barriers, the present approach provides a simple and nondestructive electrical readout that is readily applicable to a wide range of ferroelectric devices.

We quantify the resistivity modulation ratio as $\frac{\Delta\rho}{\rho} = \frac{R_{\downarrow} - R_{\uparrow}}{R_{\uparrow}}$, where $R_{\downarrow}$ ($R_{\uparrow}$) denotes the metallic resistance under the downward (upward) polarization state. Following this definition, the modulation ratio reaches 0.59 % for the PZT (100 nm)/Pt(3 nm) device in Fig. 1(c). We now investigate the mechanism responsible for the resistivity modulation. By analogy with electrochemical gating [32], we first consider a simple semiclassical model assuming a constant effective electron mass and relaxation time. The modulation arises solely from the change of carrier concentration, yielding (Supplementary Material S1-S2):

$$\frac{\Delta\rho}{\rho} = \frac{\Delta n}{n}, \tag{1}$$

where $n$ denotes the metallic carrier concentration and $\Delta n = n_{\uparrow} - n_{\downarrow}$. A down-to-up polarization reversal induces a relative increase in the carrier concentration $\Delta n/n = \delta Q/net = 2P_{\mathrm{r}}/net$, where $e$ is the electron charge, and $t$ is the thickness of the metal layer (Supplementary material S1-S2). According to the polarization hysteresis loop in Fig. 1(d), $P_{\mathrm{r}}$ of PZT is determined to be 52 $\mu C/cm^2$. Thus, for a 3-nm-thick Pt layer, a resistivity modulation ratio of 0.59 % corresponds to a carrier concentration change of $\Delta n = 2.16 \times 10^{21}$ electrons/$cm^3$ and a carrier concentration of $n = 3.66 \times 10^{23}$ electrons/$cm^3$. This value is comparable to that measured by the ordinary Hall effect for bulk Pt [33,34] ( $n = 2.84 \times 10^{23}$ electrons/$cm^3$).

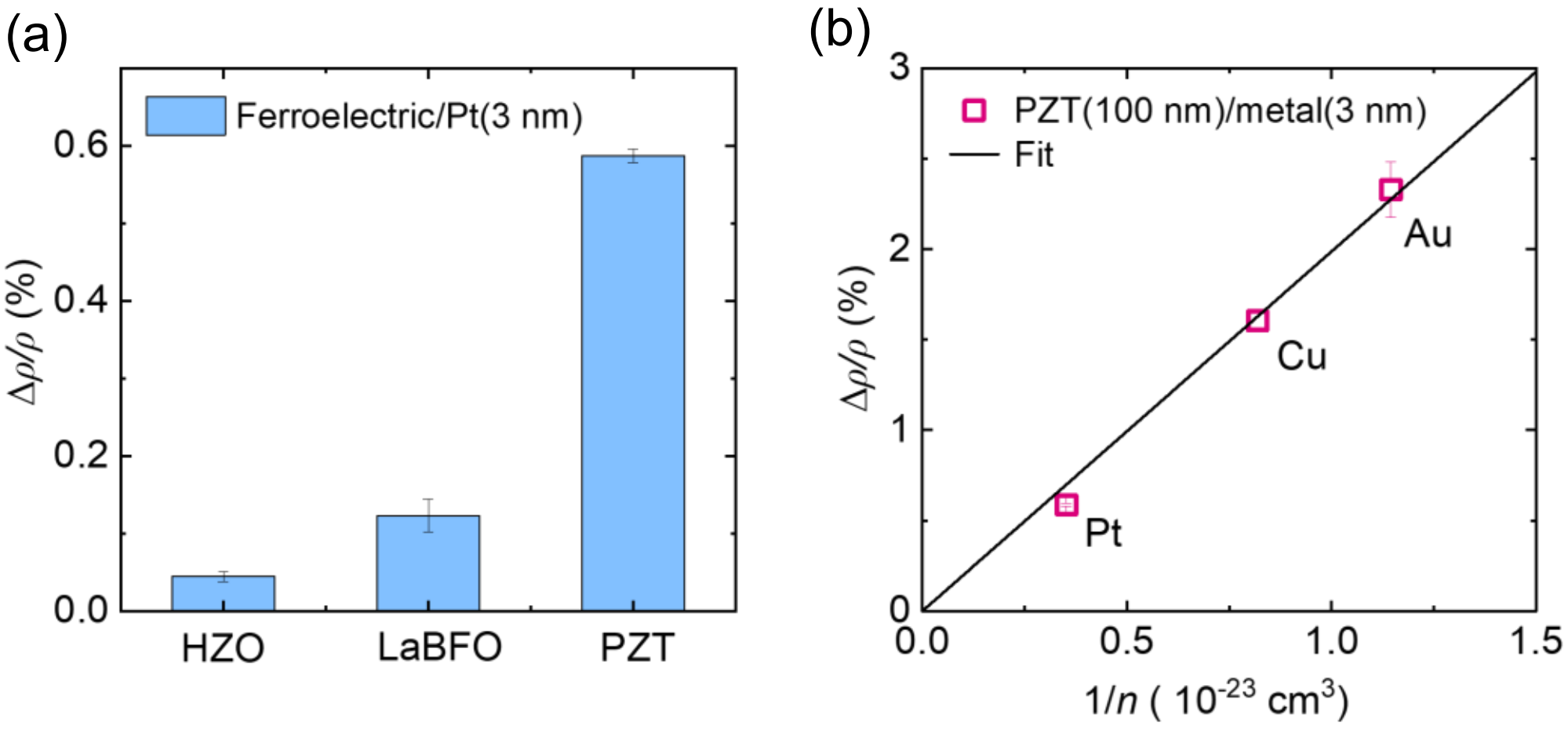

FIG. 2 Scaling of resistivity modulation in various ferroelectric-metal heterostructures. (a) Resistivity modulation ratio ($\Delta\rho/\rho$) in ferroelectric/Pt (3 nm) heterostructures with HZO (10 nm), LaBFO (60 nm), and PZT (100 nm) as the ferroelectric layer. (b) Scaling of resistivity modulation ratio ($\Delta\rho/\rho$) with inverse carrier concentration ($1/n$) for PZT(100 nm)/metal heterostructures with 3nm-thick Pt, Cu, and Au metal layers. The error bars represent the standard deviations of the resistivity modulation ratio obtained from up-to-down and down-to-up polarization switching events.

Based on the above simple analysis, the resistivity modulation $\Delta\rho/\rho$ is expected to scale with remanent ferroelectric polarization $P_r$ , and is inversely proportional to both carrier concentration $n$ and thickness $t$ of the metallic layer. We first examine the scaling behavior with $P_r$ and $n$ using various combinations of ferroelectric-metallic heterostructures while keeping the metal thickness at 3 nm. Figure (2a) plots $\Delta\rho/\rho$ as a function of $P_r$, revealing a monotonic increase with increasing $P_r$. Here, ferroelectric films of LaBFO and HZO were grown by pulsed laser deposition and atomic layer deposition, respectively. Moreover, we find that $\Delta\rho/\rho$ is proportional to $1/n$ for different metallic layers interfaced with PZT, as shown in Fig. (2b). Since the estimation of carrier concentration from the ordinary Hall effect can be affected by carrier scattering in thin films [35], we adopted the carrier concentrations of the corresponding bulk metals [33]. The fitting yields $P_r = 48 \pm 2$ $\mu C/cm^2$ for PZT, which is comparable to that obtained from PUND measurement. Notably, the ratio $\Delta\rho/\rho$ of PZT/Cu is significantly larger than that of PZT/Pt, despite the fact that Cu has significantly smaller spin-orbit coupling than Pt. This contrasts with a spin-dependent field-effect mechanism [36], for which the resistivity modulation is expected to scale with the strength of spin-orbit coupling, and instead suggests a charge-transport origin of the ferroelectric control of resistivity modulation.

Next, we investigate the impact of the metallic thickness on the resistivity modulation. To this end, a series of PZT(100 nm)/Pt($t$ nm) bilayers was deposited with Pt thickness ranging from 15 to 1 nm. Figure 2(a) shows the Pt resistivity $\rho$ as a function of the thickness $t$. The resistivity increases moderately with decreasing $t$, whereas it rises sharply for $t < 2$ nm. This enhanced resistivity in metallic thin films has been extensively studied. Several semiclassical models have been developed to explain this behavior, including the Fuchs–Sondheimer (F–S) model [37], which accounts for surface scattering, and the Mayadas–Shatzkes (M–S) model [38], which considers grain boundary scattering. Fan et al [39] further proposed an improved version of the M–S model by introducing an electron transmission coefficient across grain boundaries. We comparatively fitted the $\rho$–$t$ curve using these three models, as shown in Fig. (2a). It turns out that the Fan model shows the best agreement with our experimental results for ultrathin films with thicknesses down to 1 nm. Taking the bulk resistivity for Pt, $\rho_\infty = 12.92\ \mu\Omega$ cm (Supplementary material S4), the fitting of the $\rho$–$t$ curve using the Fan model yields a mean free path $\lambda = 11 \pm 4$ nm, a surface specularity parameter $p = 0.993 \pm 0.006$ , and a grain-boundary penetration coefficient $\zeta = 0.7 \pm 0.1$. We found that the surface specularity parameter fitted with Fan’s model is generally larger than those fitted with F–S and M–S models [13,39–41]. In addition, the grain-boundary penetration coefficient is noticeably larger than that of thicker Pt films, resulting in a reduced electron scattering length in the ultrathin limit [39].

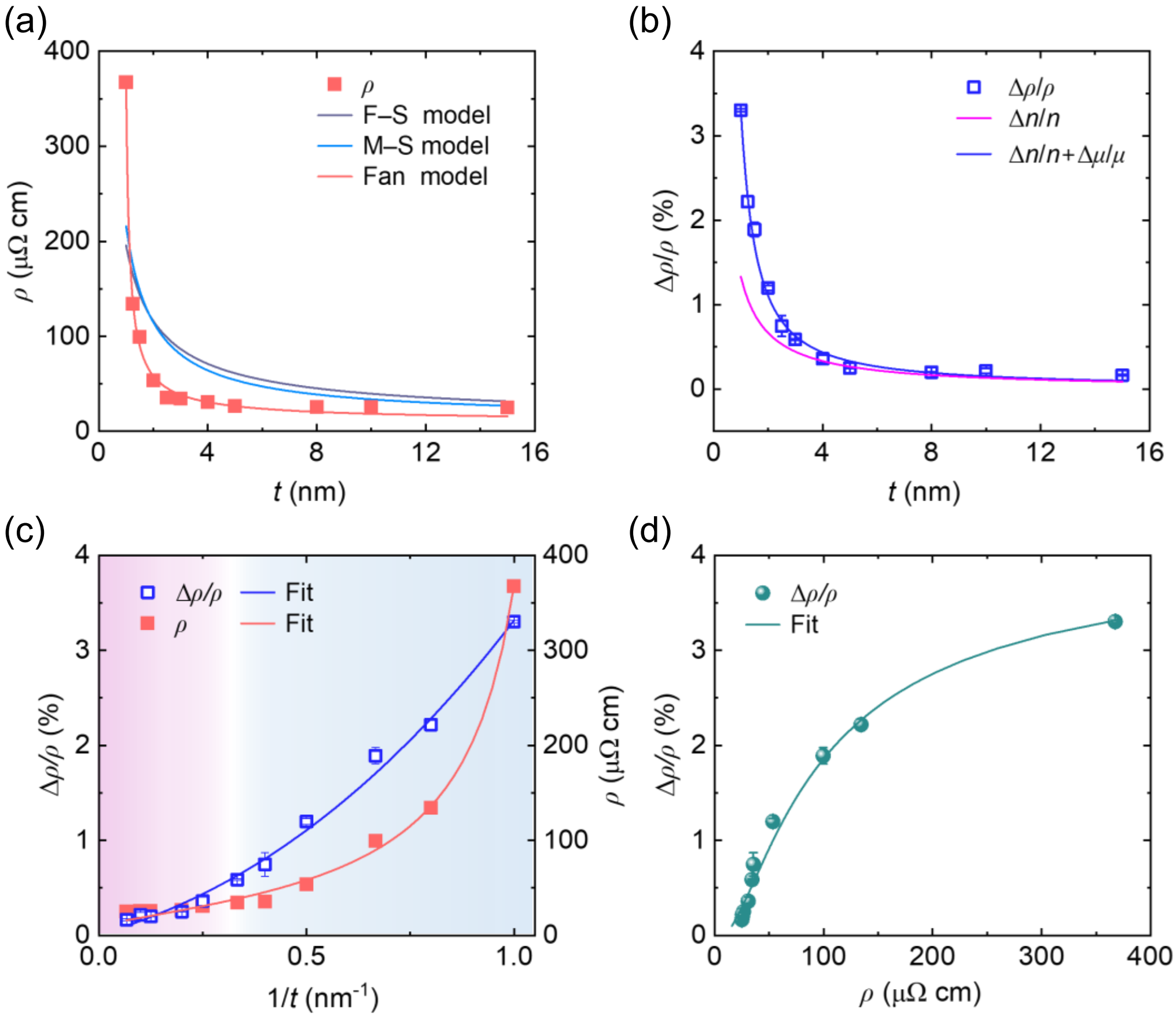

FIG. 3 Thickness dependence of Pt resistivity and its modulation ratio for PZT(100 nm)/Pt heterostructures. (a) Dependence of Pt resistivity ($\rho$) on thickness ($t$) fitted with different models. The topography measured by atomic force microscopy confirms that the Pt layer remains continuous even at $t = 1$ nm. (Supplementary material S3). (b) Resistivity modulation ratio ($\Delta\rho/\rho$) with respect to thickness. The curve was fitted with $\Delta n/n$ and ($\Delta n/n + \Delta\mu/\mu$) models, respectively. (c) Resistivity and its modulation ratio as a function of inverse thickness with corresponding fittings. With decreasing Pt thickness, the resistivity evolves from a carrier modulation ($\Delta n/n$) regime to a mixed regime of carrier and mobility modulation ($\Delta n/n + \Delta\mu/\mu$). (d) Resistivity modulation ratio versus resistivity. The fitting curve is obtained from the thickness dependence fits in (a) and (b), see text for details. The error bars of the resistivity modulation ratio are the standard deviations obtained from up-to-down and down-to-up polarization switching events.

The thickness dependence of the resistivity modulation in PZT(100 nm)/Pt($t$ nm) is shown in Fig. 3(b). Notably, the thickness dependence of $\Delta\rho/\rho$ deviates significantly from the $1/t$ scaling predicted by Eq. (1), especially when $t < 3$ nm. A clear higher-order contribution is evident in the $\Delta\rho/\rho$–$1/t$ curve, as shown in Fig. 3(c). This upturn suggests the presence of an additional mechanism contributing to the resistivity modulation. Such an additional contribution can be phenomenologically attributed to the modulation of carrier mobility induced by the ferroelectric field effect (Supplementary Material S1 – S2). Accordingly, the total resistivity modulation can be written as:

$$\frac{\Delta\rho}{\rho} = \frac{\Delta n}{n} + \frac{\Delta\mu}{\mu}, \tag{2}$$

where $\mu$ is the carrier mobility. The first term corresponds to the change in carrier concentration in the metallic layer described by Eq. (1), whereas the second term arises from the modulation of carrier mobility. Conceptually, the latter can be associated with changes in electron specularity that modulate the electron scattering at the interface [42,43]. Based on this physical picture and the Fan model, Eq. (2) can be rewritten as (Supplementary Material S2):

$$\frac{\Delta\rho}{\rho} = \frac{\Delta n}{n}\left[1 + \beta \frac{\left(\frac{1}{2} + \frac{3}{4}\frac{\lambda}{t}\right)e^{-\frac{(\xi+1)t}{\lambda}}}{1 - \left(\frac{1}{2} + \frac{3}{4}\frac{\lambda}{t}\right)\left(1 - pe^{-\frac{\xi t}{\lambda}}\right)e^{-\frac{t}{\lambda}}}\right], \tag{3}$$

where $\beta$ is a proportionality coefficient between the change in specularity and carrier concentration due to the reversal of ferroelectric polarization, given by $\delta p = \beta\Delta n/n$.

Fitting the $\Delta\rho/\rho - t$ curve in Fig. 2(b) using Eq. (3) yields $\beta = 0.075 \pm 0.013$. Accordingly, the second term in Eq. (3), i.e., the carrier-mobility modulation, makes only a minor contribution to the total resistivity modulation when t > 6 nm, where Eq. (3) can be simplified as $\Delta\rho/\rho \approx \Delta n/n$. In contrast, it becomes increasingly pronounced in magnitude when t < 3 nm, and even surpasses the carrier-concentration modulation at $t$ = 1 nm, such that $\Delta\rho/\rho \approx \Delta n/n(1 + \beta \cdot 3\lambda/4t)$. To gain further insight, we comparatively plot the Pt resistivity and its modulation ratio with respect to $1/t$ in Fig. 3(c). Here, two distinct regimes can be identified: (i) a carrier concentration modulation ($\Delta n/n$) regime where $\Delta\rho/\rho$ scales with $1/t$ at large thickness; (ii) a mixed carrier concentration and mobility modulation ($\Delta n/n + \Delta\mu/\mu$) regime at small thickness where the modulation ratio deviates from the $1/t$ trend due to an additional mobility contribution. Interestingly, at small thickness, the resistivity modulation increases less rapidly than the resistivity itself. Consequently, the relationship between $\Delta\rho/\rho$ and $\rho$ becomes nonlinear, as shown in Fig. 3(d).

As the resistivity modulation serves as an electrical signature of the ferroelectric polarization state, it provides a versatile platform for polarization-related sensing, including polarization switching, ferroelectric domain dynamics, fatigue diagnostics, and retention characterization. Importantly, the present approach relies on dc resistance measurements, avoiding the challenges associated with transient-current measurements [44–46], which are affected by $RC$ time constants and leakage current [2]. It therefore complements conventional polarization characterization by providing a simple, nondestructive electrical probe of the ferroelectric polarization state.

To demonstrate the capability of the resistivity modulation approach, we investigate domain-switching dynamics and ferroelectric fatigue as representative examples. The domain-switching dynamics is studied through the pulse-width dependence of resistivity modulation in a PZT(100 nm)/Pt(3 nm) device by varying the pulse width ($\tau_{\mathrm{p}}$) from 100 μs to 50 ns. Figure 4(a) shows the representative hysteresis loops with the pulse widths of 1 μs and 100 μs. We define the coercive field $E_{\mathrm{C}} = (E_{\mathrm{C}+} - E_{\mathrm{C}-})/2$, where $E_{\mathrm{C}+}$ and $E_{\mathrm{C}-}$ are the positive and negative coercive voltages of the resistivity modulation hysteresis loop, respectively. We find that $E_{\mathrm{C}}$ rapidly increases with decreasing $t_{\mathrm{p}}$, as shown in Fig. 4(b). This behavior reflects the kinetics of ferroelectric domain nucleation and growth under the electric field. According to the Ishibashi-Orihara model [47], $E_{\mathrm{C}}$ follows a power-law dependence on frequency as $E_{\mathrm{C}} \propto f^{\gamma}$, where $f = 1/\tau_{\mathrm{p}}$ and $\gamma$ is a parameter characterizing the domain switching dynamics. To obtain further insights, we plot $E_{\mathrm{C}}$ as a function of $f$ on a logarithmic scale in Fig. 4(c). A clear crossover is observed, separating two distinct scaling regimes. The crossover is attributed to the domain-wall creep motion at low frequencies and flow motion at high frequencies, respectively [48,49]. A critical frequency $f_{\mathrm{C}}$ of 0.31 MHz is identified, associated with $E_{\mathrm{C}}$ = 0.23 MV/cm. These values are comparable to those reported for ferroelectric switching dynamics measured using single dc electric-field pulses [50], validating the resistivity modulation as a probe for ferroelectric domain switching dynamics. Note that $f_{\mathrm{C}}$ obtained from the PUND measurement using a triangular waveform is three orders of magnitude lower than that obtained from single square pulses [48]. This difference arises because the slowly ramped triangular waveform requires a longer time for domain walls to enter the flow regime, thereby shifting the crossover to a lower frequency [48]. Figure 4(d) plots $\Delta\rho/\rho$ as a function of $\tau_p$. The resistivity modulation ratio exhibits a pronounced drop when $\tau_p < 1$ μs. This behavior can be explained by the reduction in the density of nucleated ferroelectric domains, which lowers the switched polarization fraction [51]. This implies that the domain nucleation process plays an increasingly important role in the ferroelectric domain switching dynamics below 1 μs.

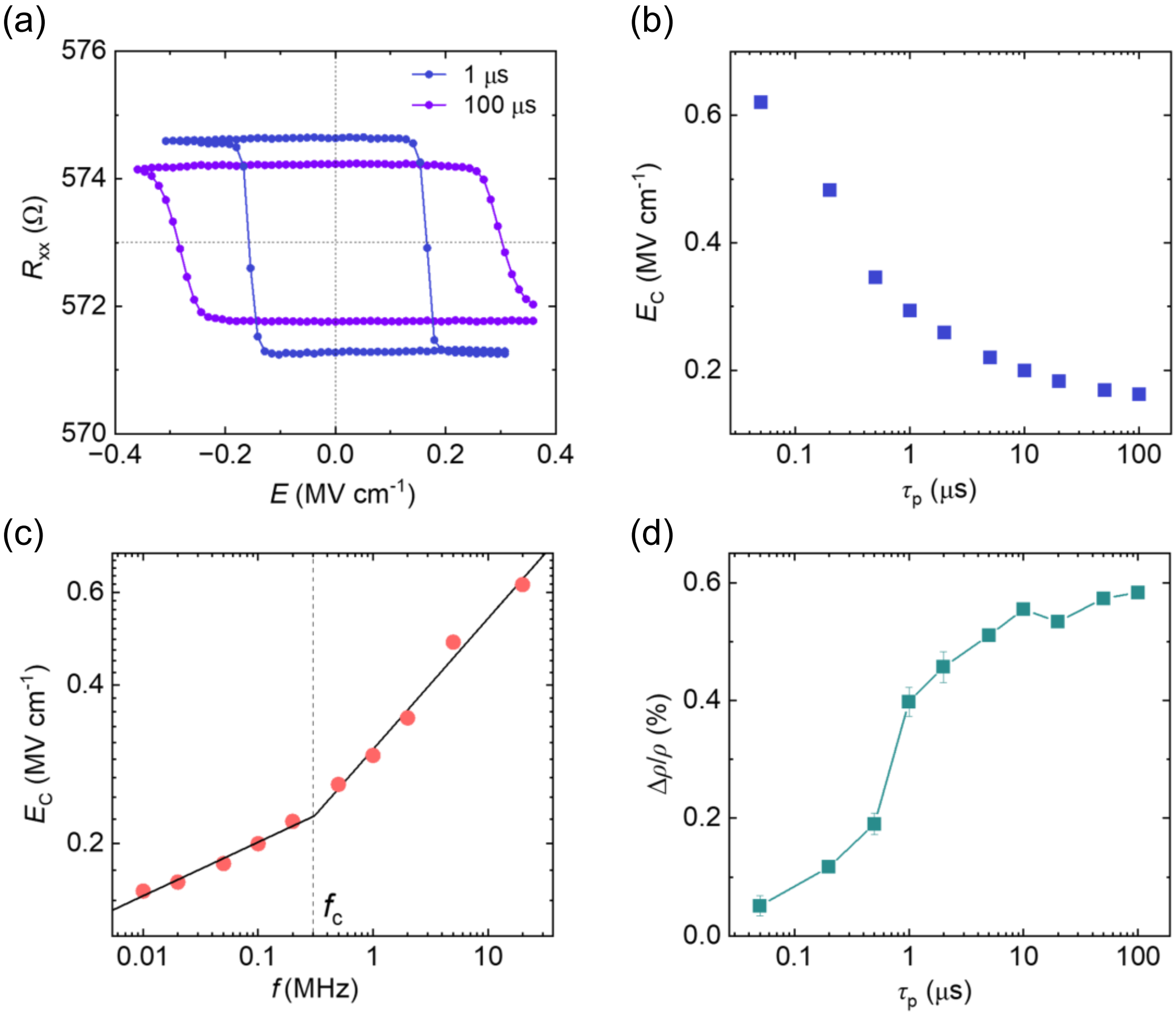

FIG. 4 Pulse-width dependence of resistivity modulation. (a) Representative resistivity modulation hysteresis loops with pulse widths of 1 μs and 100 μs. (b) Coercive electric fields ($E_C$) as a function of the pulse widths ($\tau_p$). (c) Plot of $E_C$ as a function of $f$ on a logarithmic scale. (d) Corresponding $\Delta\rho/\rho$ with respect to $\tau_p$. The error bars of the resistivity modulation ratio are the standard deviations obtained from up-to-down and down-to-up polarization switching events.

Finally, we exploit the resistivity modulation to probe the fatigue behavior of PZT. The measurement sequence is shown in Fig. 5(a). The ferroelectric polarization was cycled under continuous bipolar electric fields, while the resistance state $R_{xx}$ was periodically monitored. We tested two cases with pulse durations of 1μs and 100 μs, respectively. In each case, we repeated the poling $10^5$ times. Figures 5(b) and (c) present the evolution of $R_{xx}$ and the corresponding $\Delta\rho/\rho$. We found that $R_{xx}$ gradually decreases, which may arise from a minor reduction of interfacial defects or contact resistance during the cycling [52]. However, the resistivity modulation ratio remains unchanged for both cases, with an uncertainty of less than 10%. This is expected because PZT exhibits negligible fatigue below $10^7$ switching cycles [53], confirming that the resistivity modulation directly reflects the ferroelectric polarization.

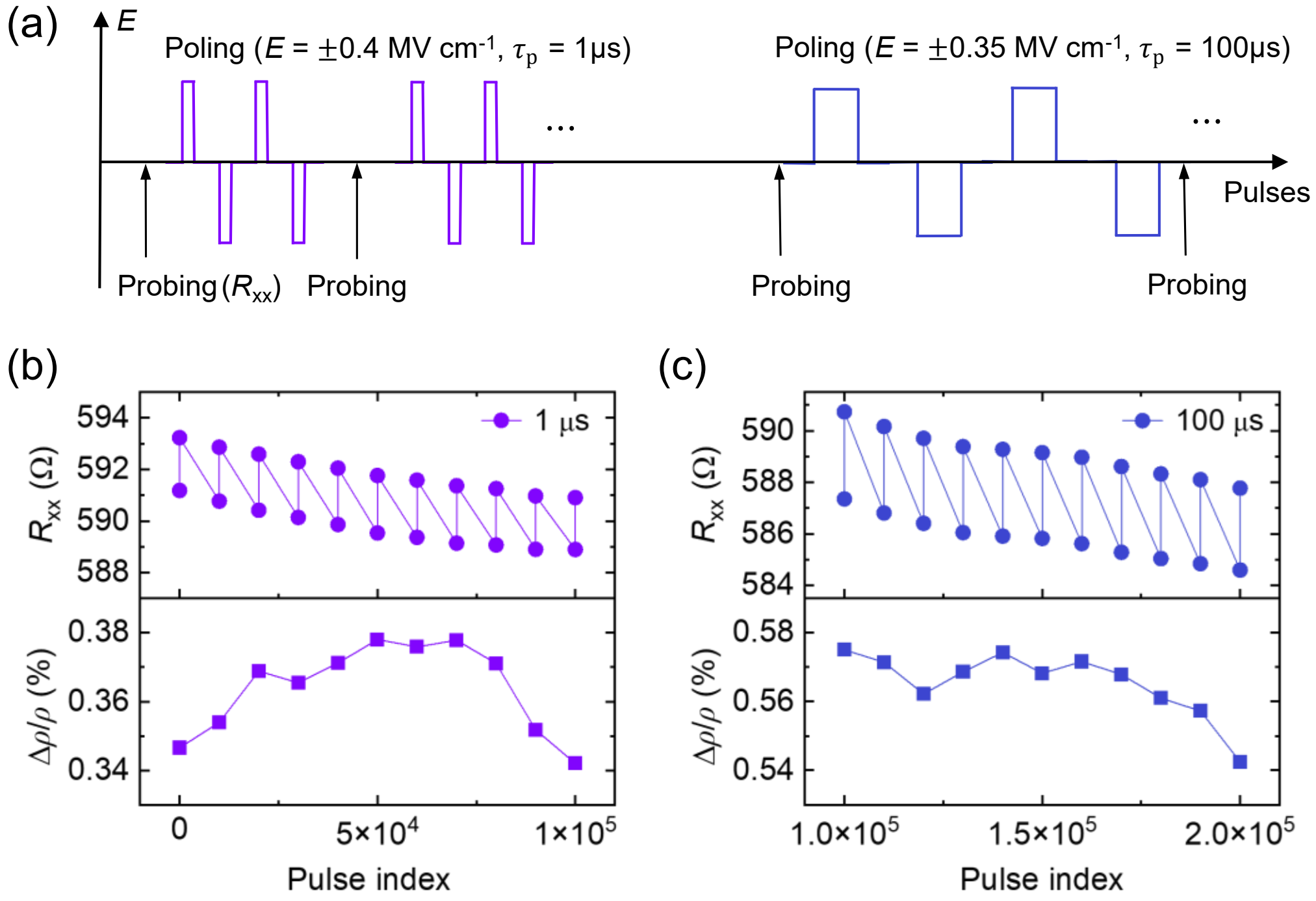

FIG. 5 Robustness of resistivity modulation. (a) Schematic of the fatigue test in a PZT(100 nm)/Pt(3 nm) device. Alternating voltage pulses were applied to pole the FE polarization, and the resistivity state ($R_{xx}$) was periodically probed every $10^4$ pulses. Pulse durations of 1 μs and 100 μs were employed for the fatigue tests. (b), (c) Plots of $R_{xx}$ and $\Delta\rho/\rho$ during the cycling.

## III. CONCLUSION

In conclusion, we have investigated the field-effect control of charge transport in ultrathin metallic films through reversible polarization switching in an adjacent ferroelectric layer. Our experimental results demonstrate robust resistivity modulation scaling with the ferroelectric polarization and charge carrier concentration, uncover a crossover from carrier-concentration modulation to mixed carrier-concentration and mobility modulation in an ultrathin limit, and reveal a nonlinear relationship between resistivity modulation and resistivity. As modern field-effect transistors enter the sub-10-nm node, channel thickness is required to be reduced towards the ultrathin limit, where the field-effect modulation of mobility can become comparable to carrier concentration [54,55]. Our findings therefore highlight the importance of mobility modulation for designing ferroelectric field-effect transistors with ultrathin conducting channels [56]. The resistance state of the metallic layer is directly coupled to the ferroelectric polarization state. Our study showcases the potential of resistivity modulation as an electrical probe of ferroelectric switching complementary to PUND measurements. It provides a valuable diagnostic tool for assessing ferroelectric polarization state, domain switching dynamics, and ferroelectric fatigue.

## AUTHOR CONTRIBUTIONS

P.G. and M.T. conceived the project. V.G., B.Y., I. E., A.B.S., and L.B.L. grew ferroelectric films. M.W., G.G., and S.R. designed experimental setups. P.N. performed preliminary measurements. M.W. deposited metallic films, fabricated devices, and performed experiments. M.W., P.G., and M.T. wrote the manuscript. All authors discussed the data and commented on the manuscript.

## ACKNOWLEDGMENTS

We acknowledge stimulating discussions with Dr. Daniele Leonelli and Dr. Chen Rui. M.T. and B.Y. acknowledge the ETH Zurich Research Grant funding under reference no. 22-2 ETH-016. M.T. acknowledges the Swiss National Science Foundation (SNSF) under projects no. 200021-231428 and 200021-236413. P.G. and M.T. acknowledge the Huawei Technologies Research & Development Belgium NV under grant no. TC20231016037.

## COMPETING INTERESTS

The authors declare no competing interests.

## DATA AVAILABILITY

The supporting data for this paper are openly available from the ETH Research Collection.

---